\documentclass[letterpaper, 10 pt, conference]{ieeeconf}

\IEEEoverridecommandlockouts    
\usepackage{amsmath,amssymb,amsfonts}
\usepackage{mathtools}
\usepackage{booktabs}
\usepackage{array}
\usepackage{bm}
\usepackage{graphicx}

\usepackage{cite}  
\usepackage{balance} 
\makeatletter
\let\NAT@parse\undefined
\makeatother
\usepackage{hyperref}
\usepackage{amsmath,amssymb,amsfonts}
\usepackage{algorithm}

\usepackage{amsthm}
\usepackage{algpseudocode}
\usepackage{graphicx}
\usepackage{textcomp}
\usepackage{xcolor}
\usepackage{subcaption}
\usepackage{longtable}
\usepackage{booktabs}    %
\usepackage{tabularx}  
\usepackage{multirow}

\newtheorem{definition}{Definition}
\newtheorem{remark}{Remark}
\newtheorem{theorem}{Theorem}
\newtheorem{lemma}{Lemma}
\newtheorem{corollary}{Corollary}

\allowdisplaybreaks

\title{\LARGE \bf
Secure Cyber-Physical Systems against
Intent-Inference Attacks
}

\author{Ling Yao$^\dagger$, Xiangyun Rao$^\dagger$,  Chongrong Fang$^\dagger$, Guangsheng Feng$^\ddagger$ and Jianping He$^\dagger$
\thanks{$^\dagger$: School of Automation and Intelligent Sensing,
Shanghai Jiao Tong University, Key Laboratory of System Control and Information Processing, Ministry of Education of China, and Shanghai Engineering Research Center of Intelligent Control and Management,
Shanghai 200240, China. E-mails: \{zero-in-ur-area, raoxiangyun, crfang, jphe\}@sjtu.edu.cn}
\thanks{
$^\ddagger$: College of Computer Science and Technology, Harbin Engineering University, 150001, Harbin, China. E-mail: fengguangsheng@hrbeu.edu.cn.
}}

\begin{document}

\maketitle

\begin{abstract}
In this paper, we investigate control-intent protection for Cyber-Physical Systems (CPSs) against intent-inference attacks. The key idea is to deploy targeted defense mechanisms along the IOC-based inference chain of the attacker. The challenges lie in: i) how to make designer's control intent unidentifiable under finite and infinite observation horizons; and ii) how to balance protection effectiveness and control performance.
Following the attacker's inference process,
we first characterize two threat regimes according to the attacker’s observation capability. Then, we develop two defense schemes, each targeting a different stage of the inference process. Specifically, Scheme A addresses finite observations at the data-to-gain stage which uses input perturbations to shape the data into a low-dimensional subspace. Scheme B addresses infinite observations at the gain-to-intent stage, which deploys a camouflaged gain whose inverse-optimal equivalence class is separated from the true parameter.
Simulations clearly shows the defense mechanism of the schemes and demonstrate the effectiveness of our method.
\end{abstract}

\section{Introduction}

Cyber-physical systems (CPSs) are widely deployed in smart grids, intelligent transportation systems, and mobile robotics \cite{han2018privacy}. CPS security has also been studied extensively. Existing research has investigated attack detection, secure state estimation, and resilient control under fixed system models or known attack patterns \cite{liu2009false,mo2009secure,amin2009safe,fawzi2014secure,teixeira2015secure,pajic2017attack}. However, advances in data-driven methods, system identification, and computing have reduced an attacker's dependence on accurate prior knowledge \cite{kumar2026cyber}. Even without an exact system model, an attacker may estimate the system dynamics from observed data \cite{qu2024control}. Therefore, how to ensure CPS security remains an important and challenging problem.

Recent attackers have achieved enhanced reasoning ability \cite{kumar2026cyber}.
Beyond the dynamics, they can also infer control intent from observed data. Disclosure of control intent can improve the attacker’s ability to predict system behaviors, thereby enabling stealthier and more targeted attacks.\cite{he2022controlsecrecy}. Thus, protecting control intent from such \textit{intent-inference attacks} is also important for CPS security. 
Taking linear CPSs as an example, where the linear quadratic regulator (LQR) is widely applied \cite{kalman1964optimal,priess2015inverseLQR}. Its state weight \(Q\) and input weight \(R\) specify the penalties on state deviations and control effort, respectively. These weights therefore encode the designer's intended performance tradeoff. Even when the weights are never transmitted, an adversary with prior knowledge of the system can use methods like inverse optimal control (IOC) to infer them from operational data \cite{ng2000algorithms,10697272,priess2015inverseLQR,zhang2019finitehorizon,yu2021systemidentification}.

Existing privacy-preserving control methods use data perturbation, differential privacy, and controller design to protect systems \cite{leny2014filtering,nandakumar2019perturbed,nozari2017differentially,farokhi2019ensuring,kawano2020controllers,yazdani2023lq,qu2026optimal}. Inverse LQR-related works have also analyzed the solvability, identifiability, and consistency of cost-parameter inference \cite{li2021identifiability,zhang2024averagedcost}.
However, these methods do not explicit consider the protection of control intent. Therefore, systematic defense schemes against intent-inference attacks remain limited.

In this paper, we focus on linear CPSs. Since the cost weights fully encode the system’s control objectives and can be inferred from observed data using IOC, we
regard the true weight pair \((Q_0,R_0)\), represented by the normalized parameter \(\theta_0\), as the control intent to be protected. We consider an attacker adopts IOC-based inference method to infer the control intent. The IOC-based inference process can be decomposed as a two-stage process. The attacker first estimates the feedback gain from the observed state-input trajectory. It then solves an inverse LQR problem to recover cost parameters compatible with the estimated gain. 
During the inference process,
the main source of uncertainty depends on the observation horizon. Under finite observations, the accuracy of feedback-gain estimation depends on the information contained in the observed trajectory. Under asymptotic observations, the attackers can identify the deployed gain accurately. 
This distinction poses two related chanllenges. The first one is how to quantify the hiding degree, i.e., the unidentifiability of control intent in terms of different observation horizon remains an open issue. The second one is  to protect the control intent while preserving considerable control performance.

To address these issues, we first define error- and probability-based unidentifiability to specify the defense objectives. We then design defense mechanisms along the two-stage inference process. Specifically, Scheme~A acts at the data-to-gain stage under finite observations, addresses attacks under finite-observations by perturbing the control input to shape the observed state trajectory toward a low-dimensional subspace. 
Scheme~B addresses the attacks under asymptotic-observation by requiring every potential parameter pair to remain sufficiently far from the true one.
Notably, both schemes impose closed-loop stability and performance-loss constraints.
The main contributions of this paper are summarized as follows:
\begin{itemize}
    \item \textbf{Adversarial Formulation:} We formulate control-intent protection problem against finite- and asymptotic-observation IOC-based attacks using error- and probability-based unidentifiability, respectively. This formulation guide us to design more targeted defense schemes against IOC-based attacks.

    \item \textbf{Data-Level Defense Scheme:} For finite observations, we derive the rank condition for unique gain identification. Using this condition, we develop an SVD-based design method of input perturbation, which increases the parameter-recovery error under the attacker model.

    \item \textbf{Intent-Level Defense Scheme:} For asymptotic observations, we establish an inverse-optimal equivalence-class separation guarantee. Then, we develop a search-based design method of camouflage gain subject to necessary constraints, which prevents the attackers from inferring the control intent in terms of probability.
\end{itemize}

\section{Preliminaries}\label{sec:II}

\subsection{System Model}

Consider a discrete linear time-invariant system
\begin{equation}
\label{eq:lti-system}
\begin{aligned}
x_{t+1}&=Ax_t+Bu_t+w_t,
\end{aligned}
\end{equation}
where $x_t\in\mathbb{R}^{n}$ and $u_t\in\mathbb{R}^{p}$  is the system state and input, respectively. 
\(w_t\) is independent Gaussian noise across time and satisfies \(\mathbb E[w_t]=0\). We assume that the system is controllable and  observable. Specifically, we consider external observers can directly fetch the states, i.e., \(y_t=x_t\) where $y_{t}\in\mathbb{R}^{m}$ is the system output. Given \(x_0\), \(Q\succeq0\) and \(R\succ0\), the designer utilizes the infinite-horizon quadradic cost function
\begin{equation}\label{eq:infinite-horizon-cost}
J_\infty\triangleq\lim_{h\to \infty}\frac{1}{h} J_h= \lim_{h\to \infty} \frac{1}{h} \sum_{t=0}^{h-1}x_t^\top Q x_t+u_t^\top R u_t,
\end{equation}
to calculate the optimal feedback gain $K^\star\in \mathbb{R}^{p \times n}$ by
\begin{equation}    \label{eq:lqr-gain}
    K^\star = (R + B^\top P B)^{-1} B^\top P A, 
\end{equation}
with \(P\) given by
\begin{equation} \label{eq:dare}
P=A^\top PA-A^\top PB (R+B^\top PB)^{-1}B^\top PA+Q.
\end{equation}

Note that the optimal feedback gain is invariant under common positive scaling of \(Q\) and \(R\). We define the (normalized) cost parameter as 
\begin{equation}
\theta\triangleq\theta(Q,R)=\begin{bmatrix}\operatorname{svec}(Q)\\ \operatorname{svec}(R)\end{bmatrix}\in\mathbf{\Theta},
\end{equation}
with
\begin{equation}
\mathbf{\Theta}\triangleq\left\{\theta(Q,R):Q\succeq0, R\succeq\underline r I, \operatorname{tr}(Q)+\operatorname{tr}(R)=1\right\},
\end{equation}
where \(\operatorname{svec}\) denotes the norm-preserving half-vectorization of a symmetric matrix.
The true parameter is \(\theta_0\triangleq\theta(Q_0,R_0)\), which is the control intent considered in this work.

Clearly, $K^\star$ is uniquely determined by the corresponding cost parameters \(\theta\). 
Let $K^\star(\theta)$ denote the optimal feedback gain associated with \(\theta\). 
For simplicity, we denote the optimal feedback gain associated with \(\theta_0\) by \(K^\star_0\).

\begin{figure}
\centering
\includegraphics[width=1.0\linewidth]{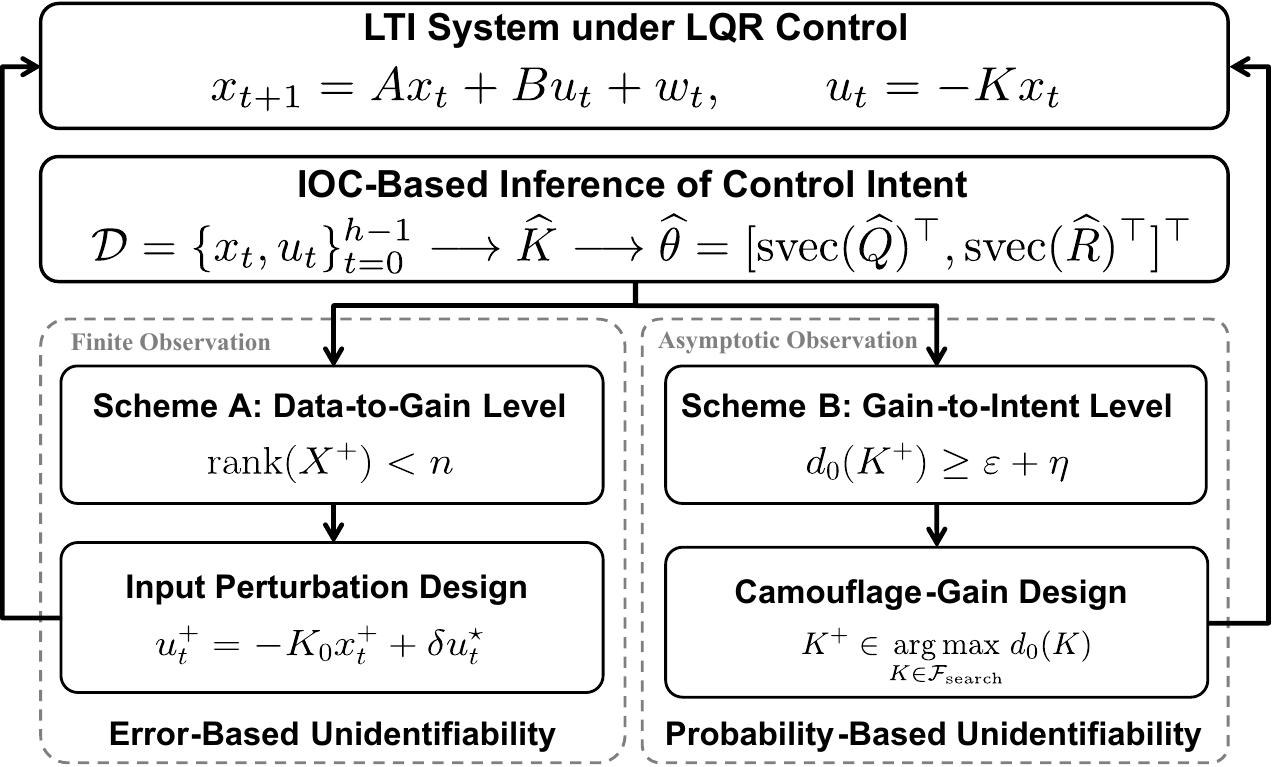}
\caption{Overview of This Paper}
\label{fig:overview}
\end{figure}

\subsection{Intent-Inference Attack Model}\label{sec:attack model}

Let $\mathcal{D} = \{x_t, u_t\}_{t=0}^{h-1}$ denote the observed trajectory, where $h$ denotes the length of trajectory. The observed state and input matrices are defined by
\[
X\triangleq
\begin{bmatrix}
x_0&x_1&\cdots&x_{h-1}
\end{bmatrix},
~U\triangleq
\begin{bmatrix}
u_0&u_1&\cdots&u_{h-1}
\end{bmatrix}.
\]

Suppose there exists an attacker aims to infer the designer's control intent, i.e., the true cost parameters from observation. The attacker has prior knowledge about \(A\) and \(B\), which is reasonable since the target model is easy to construct. Having access to system states and inputs, the attacker uses IOC to infer the control intent.

Specifically, the attacker first estimates the optimal feedback gain by minimizing the discrepancy between observed inputs and predicted inputs \cite{qu2024control}, which is formulated by
\begin{equation}
\label{eq:scheme-a-gain-solution-set}
\widehat K\in \mathcal K(\mathcal D) \triangleq
\arg \min_{K\in\mathbb R^{p\times n}} L(K,\mathcal D),
\end{equation}
with
\begin{equation}
    L(K,\mathcal{D}) = \sum_{t=0}^{h-1} \left\| u_t - \widehat{u}_t(K) \right\|^2,
    \label{eq:ioc-loss}
\end{equation}
and
\begin{equation}\label{eq:predicted_input}
    \widehat{u}_t(K)=-Kx_t,
\end{equation}
where $\widehat K$ denotes an estimate result, \(K\) denotes an arbitrary gain matrix, \(\widehat{u}_t(K)\) denotes the predicted input under \(K\) and $\mathcal K(\mathcal D)$ denotes the solution set.

After that, the attacker actually derives a set of feasible cost parameters, which is defined by
\begin{equation}
\begin{aligned}
\mathbf{\Theta}^\star(\mathcal D)=\left\{\theta\in\mathbf{\Theta}:\widehat K=K^\star(\theta), \widehat K\in \mathcal K(\mathcal D)\right\},
\end{aligned}
    \label{eq:ioc-optimal-set}
\end{equation}

To obtain the inference result from \(\mathbf{\Theta}^\star(\mathcal D)\), the attacker use \(\widehat K\) to calculate possible (normalized) cost parameters.
Formally, we define the set of possible cost parameters, i.e., the inverse-optimal equivalence class of \(\widehat K\) by
\begin{equation}\label{eq:ioc-equivalence-class}\mathcal E(\widehat K) = \left\{ \theta\in\mathbf{\Theta}: \widehat K=K^\star(\theta)\right\}.
\end{equation}

Finally, the attacker select an item from \(\mathcal E(\widehat K)\) as the inference result of the designer's control intent.

Hereafter, we call this type of attack as \textit{IOC‑based attack}. During inference,
\eqref{eq:scheme-a-gain-solution-set}  corresponds to the data-to-gain stage, while \eqref{eq:ioc-equivalence-class} corresponds to the gain-to-intent stage.

\subsection{Problem of Interest}
 
The objective of this work is to defend the system against IOC-based attacks, i.e., we aim to prevent the attacker from inferring the designer's control intent.
From the perspective of attacker, only an estimate $\widehat{\theta}$ is available from the observed trajectory \(\mathcal{D}\). For different length of \(\mathcal{D}\), i.e., the observation horizon of the attacker, we consider the following scenarios.

\subsubsection{Finite Observation}

Consider an attacker with limited observation horizon (\(h<\infty\)) who seeks to identify the optimal feedback gain \(K^\star_0\) and then recover the true cost parameters \(\theta_0\). We present the following definition.

\begin{definition}[Error-based Unidentifiability]\label{def:error unidentifiability}
Given an error threshold $\gamma>0$, the true parameter $\theta_0$ is said to be error-based unidentifiable from the observed trajectory $\mathcal D$ iff
\begin{equation}
E_{\mathrm{err}} = \mathbb{E} \left[ \left\lVert \widehat{\theta}-\theta_0 \right\rVert_2^2 \right] \ge \gamma,
\label{eq:error-based-unidentifiability}
\end{equation}
where $E_{\mathrm{err}}$ denotes the estimation error. 
\end{definition}

Definition \ref{def:error unidentifiability} characterizes the condition under which the attacker with limited observation horizon cannot recover the true parameter with accuracy better than a prescribed threshold. The proposed error-threshold formulation explicitly captures the achievable accuracy under limited measurements, which naturally aligns with the finite-observation constraint.

\subsubsection{Asymptotic Observation}
For attackers with unlimited observation horizon, we focus on whether the true cost parameters can be asymptotically recovered with arbitrary precision. Correspondingly, we have the following definition.

\begin{definition}[Probability-based Unidentifiability]\label{def:Probability-based Unidentifiability}
Given a probabilistic tolerance $\varepsilon >0$, the true parameter $\theta_0$ is said to be probability-based unidentifiable from the observed trajectory \(\mathcal{D}\) iff 
\begin{equation} \label{eq}
\lim_{h\to\infty} \mathbb{P}(\varepsilon) = \lim_{h\to\infty} \mathbb{P} \left( \left\lVert \widehat{\theta}-\theta_0 \right\rVert_2 \le \varepsilon \right) = 0,
\end{equation}
where \(\mathbb{P}(\varepsilon)\) is the probability of recovering the control intent.
\end{definition}

Note that \(\lim_{h\to\infty} \mathbb{P}(\varepsilon)=1\) for a consistent estimator, Definition \ref{def:Probability-based Unidentifiability} is the natural negation of that, thus providing a rigorous notion of asymptotic unidentifiability.

With above definitions, we specify the objective of making the designer's control intent, i.e., the true cost parameters unidentifiable. The challenges lie in: i) Direct optimization with unidentifiability conditions is highly non-convex and computationally intractable; ii) Defense mechanisms should not compromise the control performance. How to achieve the defense effect under such constraints is the core difficulty of this problem, which is also the pivotal limitation of naive noise schemes widely adopted in existing studies.

\subsection{Organization of the Solution}

To address these issues,  we give corresponding solutions based on the attacker's inference process (visulized by Fig.~\ref{fig:overview}).
At the data-to-gain stage, Scheme A makes the feedback gain difficult to be identified from the finite observed trajectory, which corresponds to Definition \ref{def:error unidentifiability} and Sec. \ref{sec:scheme A}. At the gain-to-intent stage, Scheme B equips the deployed controller with ambiguous inverse-optimal correspondence, which corresponds to Definition \ref{def:Probability-based Unidentifiability} and Sec. \ref{sec:scheme-b}.

\section{Scheme A: Information Degradation via\\ Input Perturbation}\label{sec:scheme A}

\subsection{Basic Idea and Definitions}

Scheme A acts at the data-to-gain stage of the attack chain. Specifically, \textit{Scheme A add an input perturbation \(\delta u_t\) to the control input}, which is given by 
\[u_t^+=-K^\star_0x_t^++\delta u_t,\] 
where \(x_t^+\) and \(u_t^+\) denotes the defended state and input, respectively. 
Let $\mathcal D^+\triangleq\{(x_t^+,u_t^+)\}_{t=0}^{h-1}$,
\(X^+\), \(U^+\) and \(\delta U\) denote the observed defended trajectory, state, input and perturbation matrices respectively.
The attacker estimates the optimal feedback gain with \(D^+\) by \eqref{eq:scheme-a-gain-solution-set}.
When there exist \(M\geq2\) items in \(\mathcal{K}(D^+)\), denote the gain-parameter pairs by \(\{(K^{(j)},\theta^{(j)})\}_{j=1}^{M}\), where
\begin{equation}
\label{eq:scheme-a-realizable-gains}
K^{(j)}\triangleq K^\star(\theta^{(j)})\in\mathcal K(D^+).
\end{equation}

\subsection{Optimization Problem}

Conditioned on the defended data \(\mathcal D^+\), we consider an attacker that returns \(\theta^{(j)}\) with probability \(\pi_j(\mathcal D^+)\), where
\begin{equation}
\label{eq:scheme-a-mixture-probabilities}
\mathbb P\!\left(
\widehat\theta=\theta^{(j)}
\mid\mathcal D^+
\right)
=
\pi_j(\mathcal D^+)>0,
~
\sum_{j=1}^{M}\pi_j(\mathcal D^+)=1.
\end{equation}
The conditional mean of the cost parameters is defined by
\begin{equation}
\label{eq:scheme-a-mixture-mean}
\overline\theta_A(\mathcal D^+)
\triangleq
\sum_{j=1}^{M}
\pi_j(\mathcal D^+)\theta^{(j)}.
\end{equation}
We further define
\begin{equation}
\label{eq:scheme-a-ambiguity-spread}
\Gamma_A
\triangleq
\mathbb E_{\mathcal D^+}
\left[
\sum_{j=1}^{M}
\pi_j(\mathcal D^+)
\left\|
\theta^{(j)}
-
\overline\theta_A(\mathcal D^+)
\right\|^2
\right]
\end{equation}
to measure the parameter ambiguity induced by the nonunique estimates. Now we give the following theorem.

\begin{theorem}[Gain-Mixture Error Separation]
\label{thm:scheme-a-mixture}
Let \(\gamma>0\) be the prescribed recovery-error threshold. If \eqref{eq:scheme-a-mixture-probabilities} holds and there exists a separation margin \(c>0\) such that
\begin{equation}
\label{eq:scheme-a-mixture-condition}
\Gamma_A\geq\gamma+c,
\end{equation}
then \(\theta_0\) satisfies error-based unidentifiability at \(\gamma\).
\end{theorem}

\begin{proof}
Conditioned on \(\mathcal D^+\), the attacker returns \(\theta^{(j)}\) with probability \(\pi_j(\mathcal D^+)\). Therefore,
\[
\begin{aligned}
\mathbb E\left[
\left.
\left\|
\widehat\theta-\theta_0
\right\|^2
\right|
\mathcal D^+
\right]
&=
\sum_{j=1}^{M}
\pi_j(\mathcal D^+)
\left\|
\theta^{(j)}-\theta_0
\right\|^2
\\
&\geq
\sum_{j=1}^{M}
\pi_j(\mathcal D^+)
\left\|
\theta^{(j)}
-
\overline\theta_A(\mathcal D^+)
\right\|^2.
\end{aligned}
\]

Combining \eqref{eq:scheme-a-ambiguity-spread} and \eqref{eq:scheme-a-mixture-condition} with it gives
\begin{equation}
\label{eq:scheme-a-error-bound}
E_{\mathrm{err}}
=
\mathbb E\left[
\left\|
\widehat\theta-\theta_0
\right\|^2
\right]
\geq
\Gamma_A
>
\gamma.
\end{equation}

This completes the proof.
\end{proof}

Theorem~\ref{thm:scheme-a-mixture} provides an error-based unidentifiability guarantee. The design objective of Scheme A can therefore be stated as follows: maximizing \(\Gamma_A\) by creating multiple distinct LQR-realizable gains from the observed
defended trajectory, subject to performance constraints. From \cite{10697289}, we have the following theorem.

\begin{theorem}[Condition for Unique Gain Estimation \cite{10697289}]
\label{thm:scheme-a-gain-identifiability}
\eqref{eq:scheme-a-gain-solution-set} admits a unique minimizer iff
\begin{equation}
\operatorname{rank}(X^+)=n.
\end{equation}

Otherwise, if
\begin{equation}\label{eq:scheme-a-rank-target}
\operatorname{rank}(X^+)<n,    
\end{equation}
then there exists a nonzero matrix \(\Delta K_v\in\mathbb R^{p\times n}\) such that, 
\begin{equation}
\forall \widehat K \in \mathcal{K}(D^+),~\forall\alpha\in\mathbb{R}, \quad \widehat K+\alpha\Delta K_v \in \mathcal{K}(D^+).
\end{equation}

\end{theorem}

Theorem~\ref{thm:scheme-a-gain-identifiability} shows that the feedback gain cannot be uniquely identified when \(X^+\) is rank deficient. 
Motivated by these theoretical results, Scheme A constructs an input perturbation satisfying
\eqref{eq:scheme-a-rank-target}
with other constraints.
Thus, we formulate the problem as
\begin{equation}\label{eq:Scheme-A-Problem}
\begin{aligned}
 \min_{\delta U} \quad& \|U^+ - U\|\\
 \text{s.t.}\quad&  x^+_{t+1}=Ax^+_{t}+Bu^+_{t}+w_t,\\
\quad& \operatorname{rank}(X^+)<n,\\
\quad & \|\delta u_t\|\leq\overline\delta,\\
\quad & J_h^+-J_h^0 \leq \eta_J,
\end{aligned}  
\end{equation}
where \(J_h^+\) denotes the origin (finite-horizon quadratic) cost and \(J_h^0\) denotes the defended (finite-horizon quadratic) cost.

\subsection{SVD-based Solution}

Scheme A give a feasible solution to \eqref{eq:Scheme-A-Problem}. Specifically, it first construct a rank-deficient state matrix from the observed trajectory by SVD. Then, it calculates corresponding minimum-norm input perturbation and handles the constraints.

\subsubsection{Construction of Target State Matrix}
We first define the closed-loop matrix with \(K^\star_0\) by
\begin{equation}
\label{eq:scheme-a-closed-loop-matrix}
A_{K^\star_0}\triangleq A-BK^\star_0.
\end{equation}
The corresponding observed trajectory is defined by
\begin{equation}
\label{eq:scheme-a-nominal-matrix}
X^{0}
\triangleq
\begin{bmatrix}
x_0^{0}&x_1^{0}&\cdots&x_h^{0}
\end{bmatrix}.
\end{equation}

Consider the singular value decomposition (SVD),
\begin{equation}
\label{eq:scheme-a-restricted-svd}
N_0^\top X^{0}
=
U_A\Sigma_AV_A^\top,
\end{equation}
where \(N_0\) denote a matrix whose orthonormal columns span the subspace orthogonal to \(x_0\).
Let \(u_{\min}\) be a left singular vector associated with the smallest singular value, and define
\begin{equation}
\label{eq:scheme-a-removed-direction}
a_A\triangleq N_0u_{\min}
\in
\arg \min_{\substack{\|a\|=1}}
\left\|
a^\top X^{0}
\right\|.
\end{equation}

We get the rank-deficient state matrix by
\begin{equation}
\label{eq:scheme-a-target-trajectory}
X^{\mathrm{tar}}
\triangleq
P_AX^{0}, ~P_A\triangleq I-a_Aa_A^\top.
\end{equation}
Since \(P_A\) has rank \(n-1\), \(\operatorname{rank}
\left(
X^{\mathrm{tar}}
\right)
\leq n-1\).

\subsubsection{Minimum-Norm Input Perturbation}

Let \(x_t^{\mathrm{tar}}\) denote the \(t\)-th column of \(X^{\mathrm{tar}}\). The state correction is defined by
\begin{equation}
\label{eq:scheme-a-required-correction}
c_t
\triangleq
x_{t+1}^{\mathrm{tar}}
-
A_Kx_t^{\mathrm{tar}}.
\end{equation}

The minimum-norm input perturbation is then given by
\begin{equation}
\label{eq:scheme-a-ideal-input}
\delta u_t^{\mathrm{ideal}}
\triangleq
B^\dagger c_t,
\end{equation}
where \(B^\dagger\) denotes the Moore-Penrose pseudoinverse of \(B\).

\subsubsection{Handling of Constraints}

Define the upper bound of the scaling factor as
\begin{equation}
\label{eq:scheme-a-input-scale}
\bar{s}=\begin{cases} 
\min
\left\{
1,
\min
\frac{\overline\delta}
{\|\delta u_t^{\mathrm{ideal}}\|}
\right\}, & \|\delta u_t^{\mathrm{ideal}}\|>0\\ 
\quad\quad\quad 1, & \text{else}.
\end{cases}
\end{equation}

For each \(s\in(0,\bar{s}]\), define the scaled perturbation as
\begin{equation}
\label{eq:scheme-a-scaled-input}
\delta u_t(s)
\triangleq
s\,\delta u_t^{\mathrm{ideal}},
\end{equation}
with
\begin{equation}
\label{eq:scheme-a-scaled-dynamics}
\begin{aligned}
x_{t+1}^{+}(s)
&=
A_Kx_t^{+}(s)
+
B\delta u_t(s),
\\
u_t^{+}(s)
&=
-K^\star_0x_t^{+}(s)
+
\delta u_t(s),
\end{aligned}
\end{equation}
where \(x_0^{+}(s)=x_0\). 
Obviously, all the \(\delta u_t(s)\) generated by \eqref{eq:scheme-a-scaled-input} satisfies the point-wise input constraint. 

Furthermore, we search the scaling interval for the candidates.
Let \(J_h^+(s)\) denote the defended cost corresponding to \(s\).
The performance loss constraint is defined by
\begin{equation}
\label{eq:scheme-a-performance-loss}
\Delta J_h(s)
\triangleq
J_h^{+}(s)-J_h^{0}\leq\eta_J,
\end{equation}
where \(\eta_J\geq0\) is an allowable threshold.

By selecting
\begin{equation}
\label{eq:scheme-a-final-scale}
s^\star
\triangleq
\max
\left\{
s\in(0,\bar{s}]:
\Delta J_h(s)\leq\eta_J
\right\},
\end{equation}
the input perturbation is finally given by
\begin{equation}
\label{eq:scheme-a-final-input}
\delta u_t^\star
\triangleq \delta u_t(s^*).
\end{equation}

\subsubsection{Final Results}
Finally, we obtain the defended observed trajectory as 
\[D^+= \{x_t^+(s^*), u_t^+(s^*)\}_{t=0}^{h-1},\]
which solves \eqref{eq:Scheme-A-Problem}. See Algorithm~\ref{alg:scheme-a} for details.
\begin{algorithm}[htbp]
\caption{Scheme A: Input-Perturbation Synthesis}
\label{alg:scheme-a}
\begin{algorithmic}[1]
\Require \(A,B,Q_0,R_0,x_0,h,\overline\delta,\eta_A,\gamma,c\), and the attacker selection rule

\Ensure Perturbation sequence \(\{\delta u_t^\star\}_{t=0}^{h-1}\) and its error-based unidentifiability-certification status

\State Compute \(K_0\), \(A_K\), and \(X^{0}\) using \eqref{eq:scheme-a-closed-loop-matrix}-\eqref{eq:scheme-a-nominal-matrix}.
\State Compute \(a_A\), \(P_A\), and \(X^{\mathrm{tar}}\) using \eqref{eq:scheme-a-restricted-svd}-\eqref{eq:scheme-a-target-trajectory}.
\State Compute \(\{c_t,\delta u_t^{\mathrm{ideal}}\}_{t=0}^{h-1}\) using \eqref{eq:scheme-a-required-correction}.
\State Compute \(s_u\), \(s^\star\), and \(\{\delta u_t^\star\}_{t=0}^{h-1}\) using \eqref{eq:scheme-a-input-scale}-\eqref{eq:scheme-a-final-input}.
\State Generate \(\mathcal D^+\), \(X^+\) and \(U^+\).
\State Construct \(\mathcal K(X^+,U^+)\) using \eqref{eq:scheme-a-gain-solution-set}.
\If{\(M\geq2\)}
\State Evaluate \(\{\pi_j(\mathcal D^+)\}_{j=1}^{M}\) according to the attacker selection rule.
\State Compute \(\overline\theta_A(\mathcal D^+)\) and \(\Gamma_A\) using \eqref{eq:scheme-a-mixture-mean} and \eqref{eq:scheme-a-ambiguity-spread}.
\If{\(\Gamma_A\geq\gamma+c\)}
\State \Return \(\{\delta u_t^\star\}_{t=0}^{h-1}\) with an error-based unidentifiability certificate.
\EndIf
\EndIf
\State \Return \(\{\delta u_t^\star\}_{t=0}^{h-1}\) without an error-based unidentifiability certificate.
\end{algorithmic}
\end{algorithm}

\section{Scheme B: Inverse-Optimal Equivalence-Class Separation via Structural Perturbation
}\label{sec:scheme-b}

\subsection{Basic Idea and Definitions}

Different from Scheme A, \textit{Scheme B changes the optimal correspondence between the true cost parameter \(\theta_0\) and the gain estimated by the attacker.} 
Specifically, the defender generates the deployed gain \(K^+\) from \(K^\star_0\) with \(\mathcal E(K^+) \neq \varnothing\).
Let \(\widehat K\) denote the gain estimated by the attacker, which satisfies
\begin{equation}
\label{eq:scheme-b-03}
\lim_{h\to\infty}
\mathbb P\left(
\|\widehat K-K^+\|_F>\epsilon_K
\right)=0,~ \forall \epsilon_K>0.
\end{equation}

The attacker then obtains an estimation of the true cost parameters \(\widehat\theta_h\in\mathcal{E}(\hat{K})\). Assume that
\begin{equation}\label{eq:scheme-b-05}\begin{aligned} \|K^\star(\widehat\theta_h)-\widehat K\|_F^2 \leq & \inf_{\theta\in\mathbf{\Theta}} \|K^\star(\theta)-\widehat K\|_F^2+r_h, \end{aligned}
\end{equation}
where \(r_h\) denotes the residual, which satisfies
\begin{equation}
\label{eq:scheme-b-06}
\lim_{h\to\infty}
\mathbb P\left(
r_h>\epsilon_r
\right)=0,~  \forall \epsilon_r>0,
\end{equation}

\subsection{Optimization Problem}

For any \(K\) satisfying \(\mathcal E(K)\neq\varnothing\) and any \(\theta\in\mathbf{\Theta}\), define the distance from \(\theta\) to \(\mathcal E(K)\) by
\begin{equation}
\label{eq:scheme-b-point-set-distance}
\operatorname{dist}\bigl(\theta,\mathcal E(K)\bigr)
:=
\inf_{\vartheta\in\mathcal E(K)}
\|\theta-\vartheta\|.
\end{equation}

Now we give the following lemma.

\begin{lemma}[Equivalence-Class Consistency of the Attack Chain]\label{lem:scheme-b-set-consistency}
Suppose \(\mathbf{\Theta}\) is compact and  \(F\) is continuous on \(\mathbf{\Theta}\). If \eqref{eq:scheme-b-03}, \eqref{eq:scheme-b-05} and \eqref{eq:scheme-b-06} hold, then
\begin{equation}
\label{eq:scheme-b-10}
\lim_{h\to\infty}
\mathbb P\left(
\operatorname{dist}\bigl(
\widehat\theta_h,\mathcal E(K^+))
\bigr)>\epsilon_\theta
\right)=0,~ \forall \epsilon_\theta>0,
\end{equation}
\end{lemma}
\begin{proof}[Proof sketch]
First, combining the converge condition \eqref{eq:scheme-b-03} with the near-optimality condition of inverse LQR \eqref{eq:scheme-b-05} and the residual convergence condition \eqref{eq:scheme-b-06}, we can further obtain \(K^\star(\widehat{\theta}_h) \to K^+\) via the triangle inequality. Finally, a standard compactness argument shows that the distance from \(\widehat{\theta}_h\) to the equivalence class \(\mathcal{E}(K^+)\) must converge to zero in probability, which establishes \eqref{eq:scheme-b-10}.
\end{proof}

Lemma \ref{lem:scheme-b-set-consistency} 
shows that the estimate can approach the full inverse-optimal equivalence class of the deployed gain \(K^+\) if the attacker continuously identifies the deployed gain \(K^\star(\theta^+)\). 
Thus, Scheme B considers how to design a camouflage gain \(K^+\) such that, the corresponding inverse-optimal equivalence classes is kept away from the true control intent \(\theta_0\), i.e., the distance from \(\mathcal E(K^+)\) to \(\theta_0\) is large. We then define the (recovery) distance associated with \(K\) as
\begin{equation}
\label{eq:scheme-b-15}
d_0(K)
:=
\operatorname{dist}\bigl(\theta_0,\mathcal E(K)\bigr).
\end{equation}

Now we give the following theorem.
\begin{theorem}[Inverse-Optimal Equivalence-Class Separation]\label{thm:scheme-b-separation}
Let \(\varepsilon>0\) be a recovery tolerance. Suppose that the conditions of Lemma \ref{lem:scheme-b-set-consistency} hold. If there is a separation margin \(\eta>0\) such that
\begin{equation}\label{eq:scheme-b-16}d_0(K^+)\geq\varepsilon+\eta,\end{equation}
then \(\theta_0\) satisfies probability-based unidentifiability at \(\varepsilon\).
\end{theorem}
\begin{proof}
By the triangle inequality,
\[d_0(K^+) \leq \|\widehat\theta_h-\theta_0\|_2 + \operatorname{dist} (\widehat\theta_h,\mathcal E(K^+)).
\]
Therefore, whenever 
\(\|\widehat\theta_h-\theta_0\|_2 \leq\varepsilon\)
occurs, we have
\begin{equation*}\operatorname{dist} (\widehat\theta_h,\mathcal E(K^+)) \geq d_0(K^+)-\varepsilon \geq\eta.\end{equation*}
Combining it with \eqref{eq:scheme-b-10}, we have
\[ \mathbb P \left( \|\widehat\theta_h-\theta_0\|_2 \leq\varepsilon \right)\leq \mathbb P \left( \operatorname{dist} (\widehat\theta_h,\mathcal E(K^+)) \geq\eta \right).\]
Combining it with Lemma \ref{lem:scheme-b-set-consistency} completes the proof.
\end{proof}

By Theorem \ref{thm:scheme-b-separation}, the design objective of Scheme B can therefore be stated as follows: maximize the distance between the full inverse-optimal equivalence class of the deployed gain \(K^+\) and the true parameter \(\theta_0\),  subject to performance constraints.
However, Theorem \ref{thm:scheme-b-separation} does not explain how to find candidates satisfying the condition. We therefore study the local sensitivity of \(K^\star(\theta)\), expecting it to guide the generation of search directions of possible solution.

\paragraph{Local Sensitivity} Vectorize \(K^\star(\theta)\) by
\[f(\theta)  = \operatorname{vec}(K^\star(\theta)),\]
and denote its Jacobian as
\[\operatorname{Ja}_f(\theta_0) = \frac{ \partial f(\theta) }{ \partial\theta^\top } \bigg|_{\theta=\theta_0}.
\]

Let \(T\) be an orthonormal basis of the tangent space induced by trace normalization. Define the restricted Jacobian with its singular value decomposition defined by
\begin{equation}
\label{eq:scheme-b-37}\operatorname{Ja}_{f}^{T}(\theta_0) = \operatorname{Ja}_f(\theta_0) T = U\Sigma_{\operatorname{Ja}_{f}^{T}} V^\top.    
\end{equation}

\paragraph{Search Direction} For a unit vector \(v\in\mathbb{R}^{n^2+p^2}\) and \(\alpha>0\), define
\begin{equation}\label{eq:scheme-b-candidates}
    \theta_{\alpha v}=\theta_0+\alpha v,~ K_{\alpha v}=K^\star(\theta_0+\alpha v).
\end{equation}

A Taylor expansion at \(\theta_0\) gives
\begin{equation}\label{eq:scheme-b-taylor-expansion}
\operatorname{vec} \bigl( K_{\alpha v}-K^\star_0 \bigr) = \alpha \operatorname{Ja}_f(\theta_0)v + \mathcal O(\alpha^2).    
\end{equation}

\paragraph{Control Constraints}
Let \(A_K=A-BK\) denote the closed-loop matrix with \(K\). Define the steady-state covariance \(\Sigma_K\) by
\begin{equation}
\Sigma_K = A_K\Sigma_KA_K^\top+\Sigma_w.    
\end{equation}

Under \(\theta_0\), define the steady-state average cost as
\begin{equation} 
J^0_{\infty}(K) = \operatorname{tr} \left[ (Q_0+K^\top R_0K)\Sigma_K \right].
\end{equation}

The relative performance loss with respect to \(K^\star_0\) is
\begin{equation}\label{eq:scheme_b_performance_loss} 
\ell(K) = \frac{ J^0_{\infty}(K)-J^0_{\infty}(K^\star_0) }{ J^0_{\infty}(K^\star_0) }.
\end{equation}

Let \(P_0\) be the Riccati solution for the true cost. Define
\begin{equation}
S_0=R_0+B^\top P_0B\succ0,
~c_0 = \frac{ \|S_0\|\bar\sigma_x }{ J^0_{\infty}(K^\star_0) }.
\end{equation}

With (a), (b) and (c), we give the following theorem.
\begin{theorem}[Local Performance Bound Along a Low-Sensitivity Direction]\label{thm:scheme-b-local-performance}
Assume that \(K^\star(\theta)\) is twice continuously differentiable in a neighborhood of \(\theta_0\), and that
\begin{equation}\label{eq:scheme-b-27}\|\Sigma_{K_{\alpha v}}\| \leq \sigma_x.\end{equation}

Given \(\gamma>0\), if a unit direction \(v\) satisfies
\begin{equation}\label{eq:scheme-b-30}\|\operatorname{Ja}_f(\theta_0)v\|\leq\gamma,\end{equation}
then we have
\begin{equation}\label{eq:scheme-b-31}\lim_{\alpha\to0} \sup \frac{\ell(K_{\alpha v})}{\alpha^2} \leq c_0\gamma^2.
\end{equation}
Equivalently, for sufficiently small \(\alpha\),
\begin{equation}\label{eq:scheme-b-32}\ell(K_{\alpha v}) \leq c_0\alpha^2\gamma^2 +o(\alpha^2).\end{equation}
\end{theorem}

\begin{corollary}[Local Upper-Bound Optimality of the Minimum Right-Singular Direction]\label{cor:scheme-b-min-singular}

Let \(z_{\min}\) be a unit right-singular vector associated with the smallest singular value of \(U\Sigma_{\operatorname{Ja}_{f}^{T}}\), i.e., \(\sigma_{\min}\), with
\(v_{\min}=Tz_{\min}\).
Then
\[\|\operatorname{Ja}_f(\theta_0)v_{\min}\| = \sigma_{\min} = \min_{v}\|\operatorname{Ja}_f(\theta_0)v\|.\]
With
\[\limsup_{\alpha\to0} \frac{\ell(K(\alpha,v_{\min}))}{\alpha^2} \leq c_0\sigma_{\min}^2.\]
\end{corollary}

\begin{proof}[Proof sketch]
The performance-difference identity gives
\[ J^0_{\infty}(K)-J^0_{\infty}(K_0)\leq \|S_0\|_2 \|\Sigma_K\|_2 \|K-K_0\|_F^2.
\]

Combining it with \eqref{eq:scheme-b-30} gives
\begin{equation}\label{eq:scheme-b-35}\|K(\alpha,v)-K_0\|_F^2 \leq \alpha^2\gamma^2 +o(\alpha^2).\end{equation}

Substituting \eqref{eq:scheme-b-35} into \eqref{eq:scheme-b-taylor-expansion}, using \eqref{eq:scheme-b-27}, and dividing by \(J^0_{\infty}(K_0)\) gives \eqref{eq:scheme-b-31} and \eqref{eq:scheme-b-32}.
\end{proof}

Theorem \ref{thm:scheme-b-local-performance} and Corollary \ref{cor:scheme-b-min-singular} show that a small Jacobian response helps generate candidates with a small true-performance loss. However, they do not guarantee that the inverse-optimal equivalence class of a candidate gain is far from \(\theta_0\). 
Therefore, we generate candidates along all right-singular directions, mixed directions, and random directions to find possible directions.
The optimization problem is then formulated by
\begin{equation}\label{eq:scheme-b-50}\begin{aligned} \max_{\theta_d\in\mathbf{\Theta}}\quad& d_0\bigl(K^\star(\theta_d)\bigr)\\ \mathrm{s.t.}\quad& \ell\bigl(K^\star(\theta_d)\bigr) \leq\ell_{\max},\\ & \rho\left( A-BK^\star(\theta_d) \right) \leq\bar\rho<1,
\end{aligned}\end{equation}
where \(\theta_d\) denotes the fixed candidate parameter.
\begin{remark}
Obviously, \eqref{eq:scheme-b-50} is a max–min problem. The max (outer) problem selects a candidate parameter with its corresponding controller, to maximize the recovery distance. The min (inner) problem (\(d_0\)) finds the inverse-optimal explanation that is closest to the true parameter \(\theta_0\).
Notably, the inner problem is convex for a fixed candidate \(\theta_d\). The outer map \(\theta_d\mapsto K^\star(\theta_d)\mapsto d_0(K_{\alpha v})\), however, is highly nonlinear. We therefore do not claim a globally optimal solution to the outer problem. Instead, we use a explore–exploit search-based solution guided by the local sensitivity analysis above.    
\end{remark}

\subsection{Search-Based Solution}

Scheme B first constructs a search-direction set and generate candidates. Then it prunes these candidates based on the constraints. Establishing the whole explore–exploit searching process, Scheme B ultimately give a feasible solution to \eqref{eq:scheme-b-50}.

\subsubsection{Search-Direction Set}
Map the right-singular directions in \eqref{eq:scheme-b-37} back to the full parameter space, we derive the set of right-singular directions, which is defined by
\begin{equation}
\label{eq:scheme-b-52}\mathcal V_{\mathrm{svd}} = \{v_1,\ldots,v_{d_\theta}\}.    
\end{equation}

Define
\begin{equation}\label{eq:scheme-b-53}\mathcal V_{\mathrm{mix}} = \left\{ \frac{v_{\min}+\beta v_i} {\|v_{\min}+\beta v_i\|}: v_i\in \mathcal V_{\mathrm{svd}}\setminus\{v_{\min}\}, \ \beta\in\mathcal B \right\}\end{equation}
as the set of mixing directions, where \(\mathcal B\) is a finite set of nonzero mixing coefficients. 

We also sample random unit directions from the full tangent space of the trace-normalization constraint, i.e.,
\begin{equation}\label{eq:scheme-b-54}\mathcal V_{\mathrm{rand}} = \left\{ v_{\mathrm{rand}}^{(1)}, \ldots, v_{\mathrm{rand}}^{(N_{\mathrm{rand}})} \right\},\end{equation}
where \(\mathcal V_{\mathrm{rand}}\) denotes the set of random directions.

The whole search-direction set is then defined by
\begin{equation}\label{eq:scheme-b-51}\mathcal V = \mathcal V_{\mathrm{svd}} \cup \mathcal V_{\mathrm{mix}} \cup \mathcal V_{\mathrm{rand}}.\end{equation}

\subsubsection{Feasible Steps and Candidate Generation}

For each unit direction \(v\in\mathcal V\), define the maximum feasible steps in the positive and negative directions as
\begin{equation}\label{eq:scheme-b-55}
\begin{aligned}
\alpha_{\max}^{+}(v) = \sup \left\{ \alpha\geq0: \theta_0+\alpha v\in\mathbf{\Theta} \right\},\\
\alpha_{\max}^{-}(v) = \sup \left\{ \alpha\geq0: \theta_0-\alpha v\in\mathbf{\Theta} \right\}.  
\end{aligned}
\end{equation}
Scheme B first selects a finite set of nonzero steps from the strict interior of the feasible interval, i.e.,
\begin{equation}\label{eq:scheme-b-57}\mathcal A(v) \subset \left( -\alpha_{\max}^{-}(v), \alpha_{\max}^{+}(v) \right)\setminus\{0\}.\end{equation}
For each \(\alpha\in\mathcal A(v)\), generate \(\theta_{\alpha v}\) and \(K_{\alpha v}
\) by \eqref{eq:scheme-b-candidates}.

\subsubsection{Pruning}

For each candidate \(K_{\alpha v}\), compute the relative performance loss by \eqref{eq:scheme_b_performance_loss} and denote it by \(\ell_{\alpha v}\). Retain only the candidates that satisfy

\begin{equation}\label{eq:scheme-b-constraints}\ell_{\alpha v}\leq\ell_{\max},\rho(A-BK_{\alpha v})\leq\bar\rho<1.
\end{equation}
Practically, we use \(\ell_{\max}=0.04, \bar\rho=0.98\).
We refer to this stage as \textit{pruning}, which removes candidates that violate constraints before solving the more expensive inner SDP.

\subsubsection{Explore–Exploit Searching}

Define the coarse feasible candidate set as
\begin{equation}\label{eq:scheme-b-65}\begin{aligned} \mathcal F_{\mathrm{coarse}} = \bigl\{ K_{\alpha v}: \;v\in\mathcal V, &~\alpha\in\mathcal A(v), \ell_{\alpha v}\leq\ell_{\max},\\ &~~~~~\rho(A-BK_{\alpha v})\leq\bar\rho \bigr\}. \end{aligned}\end{equation}

For each \(K_{\alpha v}\in\mathcal F_{\mathrm{coarse}}\), solve the inner problem and rank them in descending order of \(d_0(K_{\alpha v})\).
Select high-ranking seeds, \((v_s,\alpha_s)\), from several distinct search directions and
use a denser local grid around each seed step, i.e.,
\begin{equation}\label{eq:scheme-b-67}\alpha_{\mathrm{refine}} = \alpha_s+\Delta\alpha.\end{equation}

For each \(\alpha_{\mathrm{refine}}\), recompute the full evaluation chain by
\begin{equation}\label{eq:scheme-b-68}\theta_d \longrightarrow K_{\alpha v} \longrightarrow (\ell_{\alpha v},\rho_d) \longrightarrow \mathcal E(K_{\alpha v}) \longrightarrow d_0(K_{\alpha v}).\end{equation}

Retain only the candidates that still satisfy the constraints in \eqref{eq:scheme-b-constraints}, which form \(\mathcal F_{\mathrm{refine}}\). Define the set of all generated candidates that pass the screening tests as
\begin{equation}\label{eq:scheme-b-69}\mathcal F_{\mathrm{search}} = \mathcal F_{\mathrm{coarse}} \cup \mathcal F_{\mathrm{refine}}.\end{equation}

Select the final deployed gain as
\begin{equation}\label{eq:scheme-b-70}K^+ \in \operatorname*{arg\,max}_{K\in\mathcal F_{\mathrm{search}}} d_0(K).\end{equation}

After the final selection, check whether \(d_0(K^+)>\varepsilon\).
Practically, it is preferable to use the margin-based certification condition, i.e.,
$d_0(K^+)\geq\varepsilon+\eta$.
See Algorithm~\ref{alg:scheme-b} for details.

\begin{algorithm}[htbp]
\caption{Scheme B: Camouflaged-Gain Synthesis}
\label{alg:scheme-b}
\begin{algorithmic}[1]
\Require \(A,B,Q_0,R_0,\ell_{\max},\bar\rho,\varepsilon,\eta\), and the direction, step, and refinement settings
\Ensure Candidate \(K^+\) and its separation-certification status
\State Construct \(\theta_0\), and compute \(K_0=K^\star(\theta_0)\).
\State Compute \(\operatorname{Ja}_{f}^{T}(\theta_0)\) and construct \(\mathcal V\) by \eqref{eq:scheme-b-51}-\eqref{eq:scheme-b-54}.
\State For each \(v\in\mathcal V\), construct \(\mathcal A(v)\) by \eqref{eq:scheme-b-55}-\eqref{eq:scheme-b-57}.
\State Set \(\mathcal F_{\mathrm{coarse}}\gets\varnothing\).
\For{each \(v\in\mathcal V\) and \(\alpha\in\mathcal A(v)\)}
\State Generate \(\theta_d\) and \(K_d\).
\If{\(K_d\) satisfies \eqref{eq:scheme-b-constraints}}
\State Calculate \(d_0(K_d)\) and add \(K_d\) to \(\mathcal F_{\mathrm{coarse}}\).
\EndIf
\EndFor
\State Select seeds and construct \(\mathcal F_{\mathrm{refine}}\) by \eqref{eq:scheme-b-67}-\eqref{eq:scheme-b-68}.
\State Form \(\mathcal F_{\mathrm{search}}\) by \eqref{eq:scheme-b-69}, and select \(K^+\) by \eqref{eq:scheme-b-70}.
\If{\(d_0(K^+)\geq\varepsilon+\eta\)}
\State \Return \(K^+\) with a separation certificate.
\Else
\State \Return \(K^+\) without a separation certificate.
\EndIf
\end{algorithmic}
\end{algorithm}

\section{Simulation}
\label{sec:V}

We evaluate both defense schemes on two LTI systems where both of them have two control inputs. Their state dimensions are $n=2$ and $n=6$, respectively. The 2-state system is a compact benchmark, while the 6-state system is a discretized chain of three coupled masses with two boundary actuators. We use the trace normalization defined in Sec.~\ref{sec:II} and evaluate control performance using the true cost weights. Due to space limitations, we summarize the 2-state results in text and present figures only for the 6-state system.

\subsection{Scheme A: Finite-Data Ambiguity}

For the 2-state system, we set $x_0=[1,-0.25]^\top$, $h=20$, and $w_t=0$. The per-step perturbation bound is $\bar\delta=0.25$, and the finite-horizon cost may increase by at most $4\%$ relative to the unperturbed case. The perturbation has a maximum per-step norm of $0.1839$ and increases the cost by $0.36\%$. It reduces $\operatorname{rank}(X)$ from $2$ to $1$. Thus, Scheme A induces the intended data degradation within both constraints.

For the 6-state system, we set zero initial state, $h=60$, $w_t=0$, $\bar{\delta}=0.40$, and the performance budget to $4\%$. Scheme A reduces $\operatorname{rank}(X)$ from $6$ to $5$ and drives the smallest squared singular value from $8.93\times10^{-5}$ to $0$. The maximum per-step perturbation norm is $0.0999$ while the finite-horizon cost increases by only $0.0080\%$. The resulting rank deficiency admits 104 stable and LQR-realizable gain cost candidates. Under uniform selection among these candidates, $\Gamma_A=0.00362$ and the mean squared recovery error is $0.09694$.

\begin{figure}[htbp]
\centering
\includegraphics[width=\columnwidth]{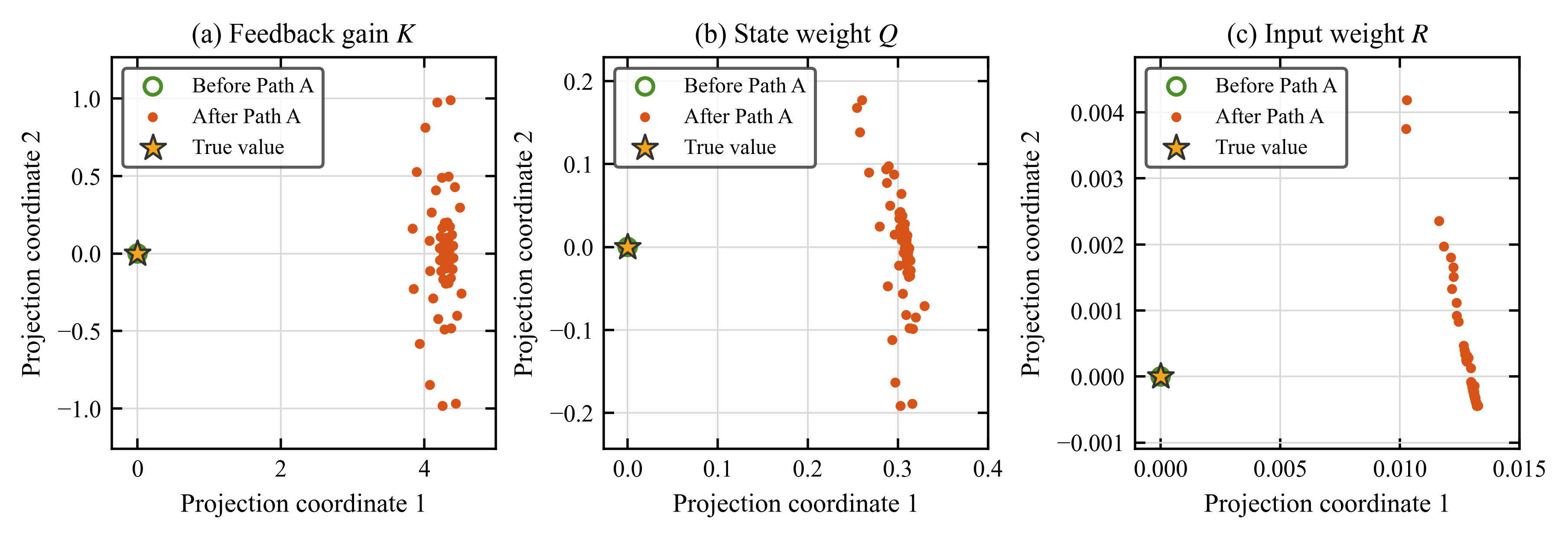}
\caption{Data-consistent candidates before and after Scheme A: (a) feedback gain $K$; (b) state weight $Q$; (c) input weight $R$. Green open circles and orange filled circles denote candidates before and after perturbation; stars mark the true values.}
\label{fig:scheme-a-final}
\end{figure}

Fig.~\ref{fig:scheme-a-final} shows the result on 6-state system. Before Scheme A, the attacker identifies a unique feedback gain from the full-rank data. After Scheme A, the feasible candidates separate from the true values in the gain and cost spaces. This verifies the intended finite-data ambiguity under the prescribed perturbation and performance constraints.

\begin{figure}[t]
    \centering
    \includegraphics[width=1.0\columnwidth]{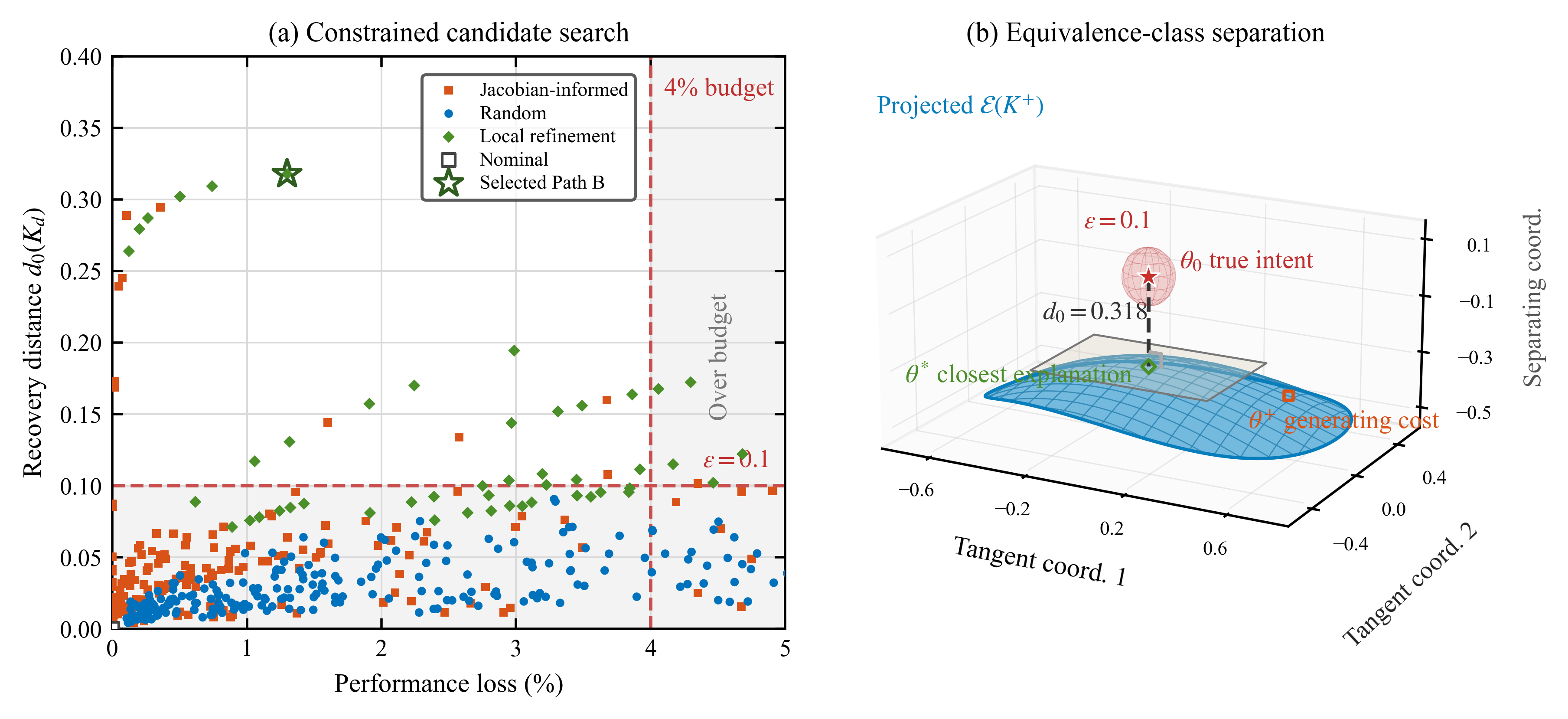}
    \caption{(a) constrained candidate search; (b) equivalence-class separation. In (a), dashed lines indicate the performance budget and recovery tolerance; the star marks the selected controller. In (b), The blue surface represents the projected inverse-optimal equivalence class; the red sphere represents the recovery-tolerance neighborhood; and the black dashed segment represents $d_0(K^+)$. The green diamond and orange square mark $\theta^\star$ and $\theta^+$, respectively.}
    \label{fig:scheme-b-final}
\end{figure}

\subsection{Scheme B: Equivalence-Class Separation}
For the 2-state system, Scheme B selects a stable controller with a $3.124\%$ performance loss and achieves $d_0(K^+)=0.5614>\varepsilon=0.1$.

For the 6-state system, we set $\Sigma_w=2.5\times10^{-3}I_6$, the performance budget to $4\%$, the closed-loop spectral-radius bound to $0.985$, and $\varepsilon=0.1$. Fig.~\ref{fig:scheme-b-final}(a) shows the candidates generated by Jacobian-informed exploration, random exploration, and local refinement. The gray regions indicate candidates that fail the recovery requirement or exceed the performance budget. The selected controller has a $1.2986\%$ performance loss and a closed-loop spectral radius of $0.9460$. Its recovery distance is $d_0(K^+)=0.3177>\varepsilon$. Since $d_0(K^+)$ is the minimum distance from $\theta_0$ to $\mathcal E(K^+)$, the full equivalence class is outside the recovery-tolerance neighborhood. Fig.~\ref{fig:scheme-b-final}(b) illustrates this separation geometrically. 
This verifies the defense effect at the level of the entire equivalence class. Under the assumptions in Sec.~\ref{sec:scheme-b}, it implies the probability unidentifiability in Definition \ref{def:Probability-based Unidentifiability}.

\section{Conclusion}
\label{sec:VI}

This paper investigated control-intent protection for CPSs against IOC-based attacks. Specifically, we studied how to prevent the attackers from recovering the control intent under finite and asymptotic observation. For finite observations, Scheme A uses input perturbations to shape the observed state trajectory into a low-dimensional subspace.
For asymptotic observations, Scheme B uses a camouflage gain to separate the apparent control intent from the true intent. 
Simulations clearly illustrate the defense mechanisms of both schemes and verify their effectiveness. 
This work reduces the ability of attackers to recover control objectives and design preferences from system operation data. It thereby improves the security of  information in CPSs.
Future directions includes: i) extension to other controllers and CPSs; ii) investigation on the representations of control intent, attack models, and unidentifiability conditions.

\balance
\bibliographystyle{IEEEtran}
\bibliography{references}

@article{han2018privacy,
  author  = {Shuo Han and George J. Pappas},
  title   = {Privacy in Control and Dynamical Systems},
  journal = {Annual Review of Control, Robotics, and Autonomous Systems},
  volume  = {1},
  pages   = {309--332},
  year    = {2018},
  doi     = {10.1146/annurev-control-060117-105018}
}

@article{leny2014filtering,
  author  = {{Le Ny}, J{\'e}r{\^o}me and George J. Pappas},
  title   = {Differentially Private Filtering},
  journal = {IEEE Transactions on Automatic Control},
  volume  = {59},
  number  = {2},
  pages   = {341--354},
  year    = {2014},
  doi     = {10.1109/TAC.2013.2283096}
}

@article{nandakumar2019perturbed,
  author  = {Lakshminarayanan Nandakumar and Riccardo M. G. Ferrari
             and Tamas Keviczky},
  title   = {Privacy-Preserving of System Model with Perturbed State
             Trajectories Using Differential Privacy: With Application
             to a Supply Chain Network},
  journal = {IFAC-PapersOnLine},
  volume  = {52},
  number  = {20},
  pages   = {309--314},
  year    = {2019},
  doi     = {10.1016/j.ifacol.2019.12.173}
}

@article{he2022controlsecrecy,
  author        = {Jianping He and Yushan Li and Lin Cai and Xinping Guan},
  title         = {I Can Read Your Mind: Control Mechanism Secrecy of
                   Networked Dynamical Systems under Inference Attacks},
  journal       = {arXiv preprint arXiv:2205.03556},
  year          = {2022},
  eprint        = {2205.03556},
  archivePrefix = {arXiv},
  primaryClass  = {eess.SY},
  doi           = {10.48550/arXiv.2205.03556}
}

@article{kalman1964optimal,
  author  = {R. E. Kalman},
  title   = {When Is a Linear Control System Optimal?},
  journal = {Journal of Basic Engineering},
  volume  = {86},
  number  = {1},
  pages   = {51--60},
  year    = {1964},
  doi     = {10.1115/1.3653115}
}

@article{priess2015inverseLQR,
  author  = {M. Cody Priess and Richard Conway and Jongeun Choi
             and {Popovich, Jr.}, John M. and Clark Radcliffe},
  title   = {Solutions to the Inverse {LQR} Problem With Application
             to Biological Systems Analysis},
  journal = {IEEE Transactions on Control Systems Technology},
  volume  = {23},
  number  = {2},
  pages   = {770--777},
  year    = {2015},
  doi     = {10.1109/TCST.2014.2343935}
}

@article{kawano2020controllers,
  author  = {Yu Kawano and Ming Cao},
  title   = {Design of Privacy-Preserving Dynamic Controllers},
  journal = {IEEE Transactions on Automatic Control},
  volume  = {65},
  number  = {9},
  pages   = {3863--3878},
  year    = {2020},
  doi     = {10.1109/TAC.2020.2994030}
}

@article{yazdani2023lq,
  author  = {Kasra Yazdani and Austin Jones and Kevin Leahy
             and Matthew T. Hale},
  title   = {Differentially Private {LQ} Control},
  journal = {IEEE Transactions on Automatic Control},
  volume  = {68},
  number  = {2},
  pages   = {1061--1068},
  year    = {2023},
  doi     = {10.1109/TAC.2022.3148710}
}

@article{zhang2019finitehorizon,
  author  = {Han Zhang and Jack Umenberger and Xiaoming Hu},
  title   = {Inverse Optimal Control for Discrete-Time Finite-Horizon
             Linear Quadratic Regulators},
  journal = {Automatica},
  volume  = {110},
  pages   = {108593},
  year    = {2019},
  doi     = {10.1016/j.automatica.2019.108593}
}

@article{yu2021systemidentification,
  author  = {Chengpu Yu and Yao Li and Hao Fang and Jie Chen},
  title   = {System Identification Approach for Inverse Optimal Control
             of Finite-Horizon Linear Quadratic Regulators},
  journal = {Automatica},
  volume  = {129},
  pages   = {109636},
  year    = {2021},
  doi     = {10.1016/j.automatica.2021.109636}
}

@article{li2021identifiability,
  author  = {Yibei Li and Bo Wahlberg and Xiaoming Hu},
  title   = {Identifiability and Solvability in Inverse Linear Quadratic
             Optimal Control Problems},
  journal = {Journal of Systems Science and Complexity},
  volume  = {34},
  number  = {5},
  pages   = {1840--1857},
  year    = {2021},
  doi     = {10.1007/s11424-021-1245-3}
}

@article{zhang2024averagedcost,
  author  = {Han Zhang and Axel Ringh},
  title   = {Inverse Optimal Control for Averaged Cost per Stage
             Linear Quadratic Regulators},
  journal = {Systems \& Control Letters},
  volume  = {183},
  pages   = {105658},
  year    = {2024},
  doi     = {10.1016/j.sysconle.2023.105658}
}

@ARTICLE{10697289,
  author={Mao, Xiangyu and He, Jianping},
  journal={IEEE Transactions on Automatic Control}, 
  title={Unidentifiability of System Dynamics: Conditions and Controller Design}, 
  year={2025},
  volume={70},
  number={2},
  pages={1380-1387},
  doi={10.1109/TAC.2024.3469392}}

@article{qu2026optimal,
  author  = {Chendi Qu and Jianping He and Jialun Li and Xiaoming Duan},
  title   = {Optimal Unpredictable Control for Linear Systems},
  journal = {Automatica},
  volume  = {188},
  pages   = {112940},
  year    = {2026},
  doi     = {10.1016/j.automatica.2026.112940}
}

@inproceedings{ng2000algorithms,
  author    = {Andrew Y. Ng and Stuart J. Russell},
  title     = {Algorithms for Inverse Reinforcement Learning},
  booktitle = {Proceedings of the Seventeenth International Conference on Machine Learning},
  pages     = {663--670},
  publisher = {Morgan Kaufmann},
  year      = {2000}
}

@article{nozari2017differentially,
  author  = {Erfan Nozari and Pavankumar Tallapragada and Jorge Cort{\'e}s},
  title   = {Differentially Private Average Consensus: Obstructions, Trade-Offs, and Optimal Algorithm Design},
  journal = {Automatica},
  volume  = {81},
  pages   = {221--231},
  year    = {2017},
  doi     = {10.1016/j.automatica.2017.03.016}
}

@article{farokhi2019ensuring,
  author  = {Farhad Farokhi and Henrik Sandberg},
  title   = {Ensuring Privacy with Constrained Additive Noise by Minimizing Fisher Information},
  journal = {Automatica},
  volume  = {99},
  pages   = {275--288},
  year    = {2019},
  doi     = {10.1016/j.automatica.2018.10.012}
}

@article{kumar2026cyber,
  title={Cyber Security Threats and Challenges in CPS},
  author={Kumar, Nishant},
  journal={AI and Cyber Security in Cyber-Physical Systems},
  pages={53--78},
  year={2026},
  publisher={Springer}
}

@article{qu2024control,
  title={Control law learning based on LQR reconstruction with inverse optimal control},
  author={Qu, Chendi and He, Jianping and Duan, Xiaoming},
  journal={IEEE Transactions on Automatic Control},
  volume={70},
  number={2},
  pages={1350--1357},
  year={2024},
  publisher={IEEE}
}

@ARTICLE{10697272,
  author={Qu, Chendi and He, Jianping and Duan, Xiaoming},
  journal={IEEE Transactions on Automatic Control}, 
  title={Control Law Learning Based on LQR Reconstruction With Inverse Optimal Control}, 
  year={2025},
  volume={70},
  number={2},
  pages={1350-1357},
  doi={10.1109/TAC.2024.3469788}}

@inproceedings{liu2009false,
  author    = {Yao Liu and Peng Ning and Michael K. Reiter},
  title     = {False Data Injection Attacks Against State Estimation
               in Electric Power Grids},
  booktitle = {Proceedings of the 16th ACM Conference on Computer
               and Communications Security},
  pages     = {21--32},
  publisher = {ACM},
  year      = {2009},
  doi       = {10.1145/1653662.1653666}
}

@inproceedings{mo2009secure,
  author    = {Yilin Mo and Bruno Sinopoli},
  title     = {Secure Control Against Replay Attacks},
  booktitle = {2009 47th Annual Allerton Conference on Communication,
               Control, and Computing},
  pages     = {911--918},
  publisher = {IEEE},
  year      = {2009},
  doi       = {10.1109/ALLERTON.2009.5394956}
}

@inproceedings{amin2009safe,
  author    = {Saurabh Amin and Alvaro A. C{\'a}rdenas and Shankar Sastry},
  title     = {Safe and Secure Networked Control Systems Under
               Denial-of-Service Attacks},
  booktitle = {Hybrid Systems: Computation and Control},
  series    = {Lecture Notes in Computer Science},
  volume    = {5469},
  pages     = {31--45},
  publisher = {Springer},
  year      = {2009},
  doi       = {10.1007/978-3-642-00602-9_3}
}

@article{fawzi2014secure,
  author  = {Hamza Fawzi and Paulo Tabuada and Suhas Diggavi},
  title   = {Secure Estimation and Control for Cyber-Physical Systems
             Under Adversarial Attacks},
  journal = {IEEE Transactions on Automatic Control},
  volume  = {59},
  number  = {6},
  pages   = {1454--1467},
  year    = {2014},
  doi     = {10.1109/TAC.2014.2303233}
}

@article{teixeira2015secure,
  author  = {Andr{\'e} Teixeira and Iman Shames and Henrik Sandberg
             and Karl H. Johansson},
  title   = {A Secure Control Framework for Resource-Limited Adversaries},
  journal = {Automatica},
  volume  = {51},
  pages   = {135--148},
  year    = {2015},
  doi     = {10.1016/j.automatica.2014.10.067}
}

@article{pajic2017attack,
  author  = {Miroslav Pajic and Insup Lee and George J. Pappas},
  title   = {Attack-Resilient State Estimation for Noisy Dynamical Systems},
  journal = {IEEE Transactions on Control of Network Systems},
  volume  = {4},
  number  = {1},
  pages   = {82--92},
  year    = {2017},
  doi     = {10.1109/TCNS.2016.2607420}
}
\end{document}